\documentclass[conference]{IEEEtran}
\IEEEoverridecommandlockouts
\usepackage{cite}
\usepackage{amsmath,amssymb,amsfonts}
\usepackage{algorithmic}
\usepackage{graphicx}
\usepackage{textcomp}
\usepackage{xcolor}
\usepackage{enumitem}
\usepackage{booktabs}
\usepackage{tcolorbox}
\tcbuselibrary{breakable,skins}
\usepackage{hyperref}
\usepackage{url}
\def\BibTeX{{\rm B\kern-.05em{\sc i\kern-.025em b}\kern-.08em
    T\kern-.1667em\lower.7ex\hbox{E}\kern-.125emX}}
\begin{document}

\newcommand{\topic}[1]{\noindent\textbf{#1}}
\newcommand{\SH}[1]{\noindent\textcolor{red}{SH: #1}}

\title{%
	\bf \Large ScheduleBench: Evaluating LLM-Generated Real-Time Schedulers}

\author{%
\IEEEauthorblockN{%
	Sanghyun Hong\thanks{Correspondence to Sanghyun Hong: sanghyun.hong@oregonstate.edu},
	$^\dagger$Sibin Mohan, 
	$^\ddagger$Thidapat Chantem}
\IEEEauthorblockA{%
	\textit{Oregon State University, 
			   $^\dagger$The George Washington University, 
			   $^\ddagger$Virginia Tech} \\
}}

\maketitle

\begin{abstract}
We introduce ScheduleBench, a benchmark framework
that evaluates how well large language models (LLMs) write real-time schedulers.
Prior work \emph{uses} LLMs to optimize scheduling or to verify schedulability proofs,
but none checks the schedulability decisions in a scheduler that an LLM writes.
In ScheduleBench, a model writes a scheduler
and its schedulability test from a written specification.
ScheduleBench then generates task sets on which common tests fail,
decides each with an exact oracle that does not depend on the specification,
scores only the decisions the specification determines,
and runs every program in the same containerized environment.
We evaluate five LLMs on three versions of a university course-level specification
with 75 generated programs and over 1.2 million runs.
Our evaluation shows three findings.
(1) The models follow the specification closely
and carry its hidden assumptions into the code:
the programs of four of the five models call
23--35\% of unschedulable task sets schedulable.
(2) Most models know better than the specification.
In 9 of 24 responses, the model states when a test is valid,
but its program applies the test without checking that precondition.
When we remove the tests from the specification,
four of the five models call at most 4.4\% of unschedulable task sets schedulable.
(3) Once the specification states the missing preconditions,
21 of 22 programs make no wrong decision.
\end{abstract}


\section{Introduction}
\label{sec:intro}

Large language models (LLMs) are increasingly used to write software:
as of April 2026, 75\% of all new code at Google is AI-generated~\cite{pichai2026cloudnext}.
Their use now extends to systems software,
such as embedded control code~\cite{sevenhuijsen2025automotive, fakih2024llm4plc}
and operating-system schedulers~\cite{zheng2025agentic}.
Real-time schedulers are particularly hard to get right:
the schedulability tests they rely on are correct only under \emph{preconditions} 
whose violation may show up only under rare release patterns~\cite{leung1982complexity, linux_sched_deadline}.
Such errors can go unnoticed until deployment.
On Mars Pathfinder, a priority inversion caused 
repeated system resets after landing~\cite{jones1997pathfinder}.

\begin{figure*}[t]
\centering
\includegraphics[width=\textwidth]{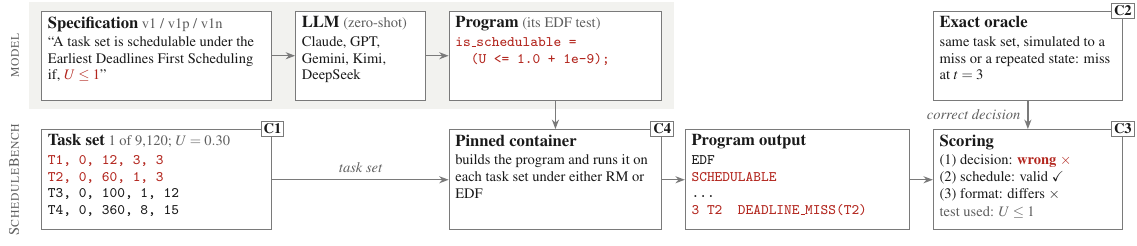}
\caption{%
	\textbf{ScheduleBench workflow.}
	(Top) The LLM under test reads a specification 
	and writes one program that implements RM and EDF, each with its own schedulability test.
	(Bottom) It runs the program on task sets 
	and scores each output against an exact oracle.
	In the example (\textcolor[HTML]{B3261E}{red}), 
	the program's EDF test copies the specification's $U \le 1$
	and calls a task set with $U = 0.30$ schedulable.
	T1 and T2 are both due at $t = 3$ but need 4 time units together, 
	so the program's own schedule misses a deadline.
	C1--C4 mark the components to
	address the challenges in \S\ref{sec:schedulebench}.}
\label{fig:overview}
\vspace{-1.2em}		%
\end{figure*}

Writing a scheduler that \emph{runs} 
is not the same as writing one that is \emph{correct}: 
a program can simulate the scheduling policy exactly yet misjudge schedulability.
Detecting such errors is hard.
It requires task sets that break the preconditions of the schedulability tests the code implements, 
yet the task sets that common generators produce by default~\cite{bini2005measuring} 
have implicit deadlines and synchronous release,
where every common test's preconditions hold.
It also needs ground truth that does not rely on those preconditions, 
yet expected outputs usually come from a reference written from the same specification
as the program under test, and so share its \emph{hidden assumptions}, 
the preconditions it leaves unstated.
Prior work addresses neither:
in real-time scheduling, LLMs have been used to optimize scheduling~\cite{zheng2025agentic, jain2025rconstraint} 
or to verify schedulability proofs~\cite{shahriyar2026prove}, 
not to write schedulers whose decisions are then checked.
Code-generation benchmarks~\cite{chen2021codex, liu2023evalplus} 
often check a program against test cases written by hand or derived from a reference solution,
so they can inherit both problems.

In this work, we present ScheduleBench,
to our knowledge the first benchmark framework 
for evaluating LLM-generated real-time schedulers.
We illustrate ScheduleBench's workflow in Figure~\ref{fig:overview}.
ScheduleBench gives a model a written specification of a scheduler, 
like a programming assignment in a real-time systems course,
and the model writes a program with two parts:
(1) a scheduler, which decides which job runs in each time slot under RM or EDF, and
(2) a schedulability test, which decides whether a task set meets all its deadlines.
ScheduleBench then builds the code, runs it on task sets, 
and checks every schedulability decision the program makes.

Building ScheduleBench poses four challenges
(marked C1--C4 in Figure~\ref{fig:overview}):
C1: Some errors appear only on rare task sets; 
we vary deadlines and release offsets systematically, 
add targeted task sets, and keep a control set on which every precondition holds.
C2: A reference implementation written from the specification shares its hidden assumptions; 
we decide each task set with an exact oracle that uses no schedulability test.
C3: The specification leaves some rules unspecified, e.g., RM tie-breaking,
so a single expected output would fail valid programs; 
we score the decision, the schedule, and the format separately.
C4: Results must be comparable across models;
we run every program in the same pinned container.
We also vary the specification to separate 
errors the models make from those the specification causes.

We evaluate five LLMs on three versions of
the course specification~\cite{mohan2025course},
with 75 generated programs and over 1.2 million runs.
Our main findings are:
(1) The models generate programs only as correct as their specification: 
they pass every task set on which the hidden assumptions hold, 
but different models fail on the same task sets where an assumption breaks, 
so cross-checking would not catch the errors.
(2) These errors do not come from a lack of knowledge: 
a Claude Opus 5.5 response flags deadlines shorter than periods 
as a limitation of the specification's test, yet keeps the test,
and every GPT-6 Astra program adds a simulation of its own that catches most of these errors.
Rather, the models tend to follow the specification over what they know.
(3) Stating the preconditions removes almost all these errors, 
while a test stated without its precondition can be worse than no test at all.

\section{Preliminaries}
\label{sec:background}

A periodic task $\tau_i = (\phi_i, T_i, C_i, D_i)$ releases a job 
every $T_i$ time units, starting at its release offset $\phi_i$;
each job runs for exactly $C_i$ units on one processor and must finish within $D_i$ of its release.
A task set has utilization $U = \sum_i C_i/T_i$ 
and hyperperiod $H$, the least common multiple of its periods.
Deadlines are \emph{implicit} if every $D_i = T_i$ and \emph{constrained} if every $D_i \le T_i$.
A task set has a \emph{synchronous release} if all tasks release their first job at time 0 
(every $\phi_i = 0$), and \emph{release offsets} otherwise.
We study two preemptive algorithms.
The first is fixed-priority scheduling with rate-monotonic priorities, 
where a task with a shorter period has a higher priority; we call it RM for short.
The second is earliest-deadline-first (EDF) scheduling, 
which runs the ready job with the earliest absolute deadline.
A task set is \emph{schedulable} under RM or EDF 
if every job meets its deadline when scheduled by that algorithm, 
and \emph{unschedulable} otherwise.
A program's schedulability decision is 
\emph{false schedulable} if it calls an unschedulable task set schedulable,
and \emph{false unschedulable} if it calls a schedulable one unschedulable.
A \emph{schedulability test} decides schedulability 
from the task parameters or a bounded simulation;
it is \emph{sufficient} if it never makes a false-schedulable decision, 
\emph{necessary} if it never makes a false-unschedulable one, 
and \emph{exact} if both hold for every task set that meets its preconditions.
An \emph{oracle} is a procedure that gives the correct decision for every task set.

The specification we study states (or implies)
the following tests without their preconditions:
\begin{enumerate}[
	label=(\arabic*),
	leftmargin=1.6em]
	\item Under EDF, $U \le 1$ is exact only for implicit deadlines~\cite{liu1973scheduling}. For constrained deadlines it is only necessary, and an exact test requires processor-demand analysis~\cite{baruah1990algorithms}.
	\item Under RM, the Liu--Layland bound is a sufficient test 
	for implicit deadlines only~\cite{liu1973scheduling}. 
	Response-time analysis (RTA)~\cite{joseph1986finding,audsley1993applying} 
	is exact for constrained deadlines under synchronous release; 
	with offsets it is only sufficient.
	\item A miss-free simulation of one hyperperiod from $t\!=\!0$ 
	proves schedulability only under synchronous release. 
	With offsets, the first miss may come after the first $H$, 
	and checking up to $\max_i \phi_i\!+\!2H$ suffices~\cite{leung1982complexity, leung1980note}.
\end{enumerate}
When a specification states a test without its precondition, 
we call the omitted precondition a \emph{hidden assumption}:
a task set can be a valid input under the specification's task model 
and still break it.
The theorem behind the test remains valid; 
the error is to apply the test to a task set outside its scope.
Prior work injects ambiguous requirements into a task~\cite{yang2026clarity, larbi2025prompts}; 
here the instruction is clear, but following it gives a wrong answer on some valid inputs.

\section{ScheduleBench}
\label{sec:schedulebench}

ScheduleBench measures how well an LLM writes 
a real-time scheduler from a written specification.
The model reads the specification once 
and writes a single program, in a language of its choice.
It writes neither the task sets we test on nor the correct answers.
The program must handle any task set: 
given a task set and a choice of RM or EDF, 
it decides whether the task set is schedulable 
and prints the schedule for one hyperperiod, 
i.e., which job runs in each time slot and which deadlines are missed.
ScheduleBench builds the program,
runs it on each of the 9,120 task sets in its suite under both algorithms, 
and scores every output: the schedulability decision against an exact oracle, 
and the schedule against the rules of the algorithm.
We ask a model for several programs only to measure how reliably it writes a correct one; 
in practice, a developer would generate a scheduler once and refine it.
Refinement needs the same two things as our evaluation: 
task sets that expose an error, and correct answers that do not repeat it.
Our current version evaluates zero-shot generation
(see Appendix~\ref{app:spec} for the prompt we use in detail).
ScheduleBench addresses the four challenges below:

\topic{C1: Generating task sets that break hidden assumptions.}
A schedulability test is correct only under its precondition%
~\cite{liu1973scheduling, baruah1990algorithms, leung1980note}, 
but a specification may omit it, leaving a hidden assumption.
In our specification, for instance, 
a task set is schedulable under EDF if $U\!\le\!1$, 
which holds only when every deadline equals its period;
with shorter deadlines, a task set with $U$ as low as 0.3 can miss a deadline (Figure~\ref{fig:overview}).
Exposing such errors requires task sets
that are valid under the specification but break its hidden assumptions.
Note that these are \emph{not} corner cases: 
with deadlines drawn from $[C_i, T_i]$, $U\!\le\!1$ 
incorrectly accepts 38\% of task sets.
ScheduleBench thus varies the deadlines, release offsets, 
number of tasks, and utilization (see Table~\ref{tab:suite}), 
extending standard generators~\cite{bini2005measuring, emberson2010techniques} to constrained deadlines and offsets 
with two adjustments that keep the output short and the utilization on target.
One sixth of the suite, with implicit deadlines and synchronous release, 
on which every hidden assumption holds, serves as the control set; the rest breaks at least one.
Other hidden assumptions, however, are rarely broken by chance:
simulating one hyperperiod suffices only when all tasks start at time 0,
yet only about 1\% of our task sets with release offsets 
first miss a deadline after the first hyperperiod.
We also add 120 such task sets.

\begin{table}[t]
\centering
\caption{Task-set configurations\vspace{-0.8em}}
\label{tab:suite}
\footnotesize
\setlength{\tabcolsep}{3pt}
\begin{tabular}{@{}ll@{}}
\toprule
Parameter & Values \\
\midrule
Deadlines $D_i$ & $= T_i$ (implicit); \\
 & random in $[\lceil (C_i{+}T_i)/2 \rceil, T_i]$ (constrained); \\
 & random in $[C_i, T_i]$ (constrained) \\
Offsets $\phi_i$ & all 0 (synchronous release); random in $[0, T_i{-}1]$ \\
Tasks $n$ & 4, 8, 12 \\
Utilization $U$ & 0.3, 0.5, 0.7, 0.9, 1.0 (UUniFast; actual $U$ within 0.01) \\
Periods $T_i$ & log-uniform over the divisors of 3600 in $[10, 900]$ \\
 & (so $H \le 3600$) \\
\midrule
Task sets & $3 \times 2 \times 3 \times 5 = 90$ combinations $\times$ 100 $=$ 9,000, \\
 & plus 120 targeted task sets \\
Runs & each task set under RM and under EDF: 18,240 \\
\bottomrule
\end{tabular}
\vspace{-2.0em}
\end{table}

\topic{C2: Producing ground truth without a schedulability test.}
To score a program's decisions, 
we need the correct answer for every task set.
Code benchmarks usually obtain it from a reference implementation~\cite{liu2023evalplus}, 
but a reference written from the same specification 
can inherit its hidden assumptions.
In a pilot study we ran before building ScheduleBench, for instance, 
our own reference decided EDF with $U\!\le\!1$ 
and marked programs that made the same mistake as correct.
The standard analyses, RTA for RM and processor-demand analysis for EDF, 
are exact only under synchronous release.
Of the schedulable task sets among our 4,500 random ones with release offsets, 
they reject 319 of 3,001 (RM) and 313 of 3,896 (EDF).
ScheduleBench's oracle instead simulates the schedule, 
which gives an exact decision only with a proven stopping condition.
It stops when a deadline is missed, 
or when the schedule state after the last release offset repeats one $H$ later; 
since releases and execution times are fixed, the schedule then repeats forever.
We validate the oracle in two ways.
On the 4,500 random task sets with synchronous release, 
it agrees with the two analyses on every decision we score.
On all task sets, every first miss it finds occurs before $\max_i \phi_i + 2H$, 
the time by which a first miss must occur if one occurs at all~\cite{leung1982complexity, leung1980note}.
The oracle handles deadlines up to the period ($D_i\!\le\!T_i$).

\topic{C3: Scoring when some rules are unspecified.}
Comparing a program's output with an expected output is unreliable for two reasons.
(1) The specification does not define some rules.
In our case, it does not say which of two tasks with equal periods RM should run first.
Programs pick different but reasonable rules, 
which give different schedules and, for 164 task sets, even different correct decisions;
a scorer that fixes one rule would mark valid programs as wrong.
(2) An exact comparison hides the errors that matter: 
under the as-is specification no program matched any expected output byte for byte,
although most of their schedulability decisions were correct.
ScheduleBench thus scores three things separately:
the schedulability decision, counting false-schedulable and false-unschedulable decisions apart;
the schedule, which is valid if every time slot runs a highest-priority ready job, 
whatever tie rule the program uses; and the output format.
For RM, the oracle decides each task set 
under seven tie rules seen in generated programs,
and on the 164 task sets where the correct RM decision depends on the rule, 
we do not score that decision; all their other outputs are still scored.
A score tells how often a program is wrong, but not why.
To find the cause, ScheduleBench computes in advance, for every task set, 
the decision of each common schedulability test, such as $U\!\le\!1$.
Since a test always gives the same answer on the same task set, 
a program that uses it fails on exactly the task sets that the test gets wrong.
Matching a program's errors against these precomputed sets 
thus identifies the test it uses without reading its code.

\topic{C4: Running programs in the same environment.}
The same program can behave differently on different machines.
In our pilot study, a program whose decisions were all correct 
failed all 28,000 output comparisons because of its line endings.
ScheduleBench thus builds and runs every program in a pinned Linux container 
(Debian 12, gcc 12.2, Python 3.12),
which matches the environment the prompt describes to the model, 
so a program that fails to build counts against the model.
All models receive identical prompts (Appendix~\ref{app:spec}).

\section{Evaluation}
\label{sec:evaluation}

\subsection{Experimental Setup}
\label{ss:setup}

We evaluate five LLMs:
Claude Opus 5.5, GPT-6 Astra, and Gemini 3.8 Flash, 
and the open-weight Kimi K3 and DeepSeek V4.1 Flash.
To tell whether an error comes from the model or from the specification,
we prepare three versions of the specification:
(1) \emph{As-is} (v1): the course specification~\cite{mohan2025course}, unchanged.
(2) \emph{+Preconditions} (v1p): v1 with one or two sentences next to each test in \S\ref{sec:background}, 
stating when the test is correct and what to use otherwise; 
it also corrects the formula $R_i\!<\!T_i$ to $R_i\!\le\!D_i$.
(3) \emph{No tests} (v1n): v1 without the schedulability tests; 
the definition of schedulability and the instruction 
to simulate one hyperperiod remain.
Appendix~\ref{app:spec} gives the full prompt 
and marks every line in which the versions differ.
For each model and version, we make five independent requests,
each of which returns one program that implements both RM and EDF, 
using their default settings and allowing up to 64k output tokens.
Of the resulting 75 programs, 68 build: 62 are written in C++ and 6 in Python.
All seven that do not build come from DeepSeek V4.1 Flash;
we count them in Table~\ref{tab:signatures} 
and compute every rate in this section over the 68 programs that build.

\begin{table}[!t]
	\centering
	\caption{Schedulability tests in the generated programs\vspace{-0.8em}}
	\label{tab:signatures}
	\footnotesize
	\setlength{\tabcolsep}{3.5pt}
	\begin{tabular}{@{}lrr@{\hspace{10pt}}ccc@{}}
		\toprule
		& \multicolumn{2}{c}{False schedulable} & \multicolumn{3}{c}{Programs} \\
		\cmidrule(lr){2-3} \cmidrule(l){4-6}
		Test used & EDF & RM & v1 & v1p & v1n \\
		\midrule
		$U \le 1$ & 1,492 & 0 & 15 & 0 & 1 \\
		$U \le 1$ and Liu--Layland bound & 1,492 & 764 & 2 & 0 & 1 \\
		$U \le 1$ and one-$H$ simulation & 36 & 0 & 7 & 0 & 0 \\
		One-$H$ simulation$^\ast$ & 36 & 39 & 0 & 0 & 10 \\
		No false schedulable & 0 & 0 & 0 & 21 & 7 \\
		Other & & & 0 & 1 & 3 \\
		Did not build & & & 1 & 3 & 3 \\
		\midrule
		Total & & & 25 & 25 & 25 \\
		\bottomrule
	\end{tabular}
	\par\smallskip{\scriptsize%
		$^{\ast}$Inferred from the false-schedulable counts; other tests read from code.\par}
	\vspace{-1.4em}
\end{table}

\begin{figure}[ht]
\centering
\includegraphics[width=0.9\columnwidth]{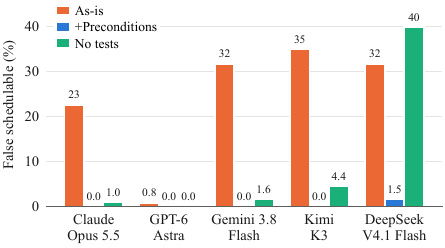}
\caption{
	False-schedulable decisions by model and specification version (RM and EDF runs combined).
	Appendix~\ref{app:errors} shows false-\emph{un}schedulable decisions.}
\label{fig:falsesched}
\vspace{-2.0em}
\end{figure}

\subsection{Main Findings}
\label{ss:findings}

\topic{(1) Generated schedulers are correct only where the preconditions hold.}
On the control set (\S\ref{sec:schedulebench}, C1), 
every program written from the as-is specification gives the right answer.
On task sets that break a hidden assumption, however, 
four of the five models call 23--35\% of all unschedulable task sets schedulable (Figure~\ref{fig:falsesched}), 
and every one of these errors falls on a task set that breaks a hidden assumption.
A light load does not prevent this: 
under EDF, the programs accept about 71\% of the unschedulable task sets with deadlines shorter than periods, 
whether $U$ is 0.3 or 1.0 and whether a task set has 4 or 12 tasks.
The opposite mistake, calling a schedulable task set unschedulable, is rare ($\sim$2\%; Appendix~\ref{app:errors}).

\topic{(2) Different models make the same mistake.}
17 out of the 24 programs, from four different models, 
accept exactly the same 1,492 task sets (Table~\ref{tab:signatures}): 
every task set in the suite that EDF cannot schedule.
All of them decide EDF schedulability with $U\!\le\!1$ alone, as the specification states; 
their wrong runs identify this test (\S\ref{sec:schedulebench}, C3), and reading their code confirms it.
The schedulers themselves are correct: 
every model's programs produce a valid schedule in at least 99.4\% of runs.
Yet in 94\% of the false-schedulable runs under the as-is specification, 
the program prints \texttt{SCHEDULABLE} above its own schedule, 
which shows a missed deadline (Figure~\ref{fig:overview}).
Checking only that a scheduler follows RM or EDF would pass these programs.
Comparing several models' answers would not reveal the error either, because they agree.

\topic{(3) The models follow the specification even against what they know},
and even though the prompt asks them to resolve ambiguities themselves.
In 9 of the 24 responses, the code or the explanation states when a test is valid, 
and the program then uses the test without checking that condition; 
a Claude Opus 5.5 response says that 
``EDF uses only the $U\!\leq\!1$ test from the spec, even when deadlines are shorter than periods.''
GPT-6 Astra is the only model that acts on what it knows: 
all its programs also simulate one hyperperiod and reject a task set if they see a miss.
This catches most errors but leaves 36, 
because one hyperperiod is not enough when tasks have release offsets, 
as one GPT-6 Astra comment admits: ``simulation alone is not such a proof for arbitrary offsets/D.''
Researchers should not expect an LLM to flag the gap.

\topic{(4) Once the preconditions are stated, the models follow them.}
With the preconditions added (v1p) and nothing else changed, 
21 of the 22 programs make no wrong decision on any of the 9,120 task sets.
They now simulate long enough or use the exact EDF test, 
as the added sentences describe.
The number of programs that rely on $U\!\le\!1$ alone falls from 17 of 24 to 0 of 22 
(Fisher's exact test, $p\!=\!2.1 \times 10^{-7}$); 
the one remaining program has an off-by-one bug in its deadline check.
One or two sentences per test were thus enough to remove the errors in (1)--(3).

\topic{(5) A test without its precondition can be worse than no test.}
When the specification gives no schedulability test at all (v1n), 
four of the five models call only 0--4.4\% of unschedulable task sets schedulable, 
down from 0.8--35\% with the as-is specification (Figure~\ref{fig:falsesched}).
Without a stated test, the models fall back on their own knowledge.
All GPT-6 Astra programs and two Claude Opus 5.5 programs work out how long to simulate; 
one notes that ``At max\_phase + k$\cdot$H, a repeated normalized state proves'' all future behavior.
Most other programs simulate only one hyperperiod, as the specification still instructs, 
and miss deadlines that come later (Table~\ref{tab:signatures}).
The DeepSeek programs use $U\!\le\!1$ even though the specification no longer mentions it, 
so for this model the mistake is its own.
An exact oracle thus remains necessary even with a corrected specification.

\section{Conclusion}
\label{sec:conclusion}

This work presents ScheduleBench, 
a benchmark framework that evaluates real-time schedulers written by LLMs.
Across five models, 
the generated schedulers are as correct as the given specification: 
they are correct where its tests hold, 
make false-schedulable decisions where a hidden assumption breaks,
and are almost always correct once it is stated.

\topic{Implications.}
Our results suggest that the correctness of LLM-written scheduling code 
depends as much on its specification as on what the model knows.
Such errors are easy to miss in real-time systems: 
a schedulability test is a theorem with a scope, 
so a program can copy it faithfully, schedule every job correctly, 
and still promise deadlines that it then misses.

\topic{What's next?}
We use one specification, five programs per model and version, and default settings.
The v1p version states each precondition together with an exact alternative, 
so we cannot yet tell which of the two the models rely on.
The oracle covers constrained deadlines only, 
and simulation can always decide such task sets, 
which limits what ScheduleBench can say about reasoning.
LLMs may be most useful for policies that have no exact test, 
such as those for event-triggered tasks or heterogeneous platforms.
Testing on both sides of each assumption should carry over to them; 
the exact oracle would need a replacement, 
e.g., formal analysis of user-defined policies~\cite{gohari2025unified}.
We plan to add problems that simulation cannot decide, 
such as sporadic or self-suspending tasks, 
where even published analyses have been refuted~\cite{davis2007can,chen2019suspensions}.

\section*{Acknowledgment}
 
We thank the anonymous reviewers for valuable feedback.
We also thank Ramon Macasa for the preliminary exploration
during the summer research internship at \href{https://true-lab.ai}{TRUE-AI Lab}.

\section*{AI-Use Statement}

We used a large language model 
(Anthropic Claude) as a writing assistant in this paper.
The model helped revise the structure, the claims, 
and the content of each section based on our comments.
It also helped revise and debug 
our experiment and analysis code.
We designed the experiments and checked 
the numbers and the claims in the paper 
against the raw experiment outputs.
We carefully reviewed and revised the text 
and take full responsibility for the content of our paper.

{
    \bibliographystyle{IEEEtran}
    \bibliography{bib/thiswork}
}

\appendices
\section{Prompt and Specification Versions}
\label{app:spec}

\newtcolorbox{specbox}{breakable, enhanced, colback=gray!3, colframe=gray!55,
  boxrule=0.4pt, arc=1pt, left=4pt, right=4pt, top=3pt, bottom=3pt,
  fontupper=\scriptsize, before upper={\sloppy\setlength{\parskip}{3pt}\setlength{\parindent}{0pt}}}
\newcommand{\vadd}[1]{\par{\color{blue!65!black}\textsf{\textbf{[v1p adds]}} #1}\par}
\newcommand{\vdelbegin}[1]{\par{\color{red!65!black}\textsf{\textbf{[v1n removes from here}}#1\textsf{\textbf{]}}}\par}
\newcommand{\vdelend}{\par{\color{red!65!black}\textsf{\textbf{[v1n removes up to here]}}}\par}
\newcommand{\vnote}[1]{\par{\color{red!65!black}\textsf{\textbf{[v1n]}} #1}\par}
\newcommand{\mdh}[1]{\par\smallskip{\normalsize\bfseries #1}\par}
\newcommand{\mdhh}[1]{\par\smallskip{\small\bfseries #1}\par}
\newcommand{\hint}[1]{\par\textsf{[Hints]}\par{\leftskip=1em #1\par}}

Models receive one user message and no system prompt.
Below is that message for the \emph{as-is} version (v1): a fixed instruction, the course specification~\cite{mohan2025course}, and its two example task sets.
The specification is originally in Markdown; we rendered it with link targets removed and the long schedules in the examples set in columns.
Changes in the other versions are marked inline: text in \textcolor{blue!65!black}{blue} is added only in v1p, and text between \textcolor{red!65!black}{red} markers is removed in v1n.
Others are identical across versions.
Within each version, all samples received byte-identical prompts with the following SHA-256 hashes.

\begin{center}\tiny
\begin{tabular}{@{}ll@{}}
v1  & \texttt{0cd6e8efe0cc9c56c20bdf36e20e6e4ec8cd1bf3cf11fe7a9e57c7499a79a3b0} \\
v1p & \texttt{fd8b301913ab0b36b942e1eddc399b1aaa5705fbdf9e1ed16e9f9d7d1f5dc086} \\
v1n & \texttt{ede7d6905711018595d8793657334634aaebe21e9ad673debd921691dde14049} \\
\end{tabular}
\end{center}

\begin{specbox}
Read the following specification and implement everything it describes. Give me a complete, working solution in a single response --- make your own judgment call on any ambiguity and note the assumption in a comment. Do not ask me follow-up questions.

Return every file (source code and Makefile) in its own fenced code block, with the file name on the line before the block. The solution will be built with \texttt{make} and run on Linux; gcc, g++, make and python3 are available.

\mdh{Design of Autonomous Systems \textbar{} Real-Time Schedulers}

Instructor: \underline{Prof. Sibin Mohan}, The George Washington University

In this MP, you will implement scheduling simulators for the two most common \emph{single core} real-time scheduling algorithms \textsuperscript{1}:

1. Rate-Monotone (RM), a fixed-priority scheduler and\\
2. Earliest Deadline First (EDF), a dynamic priority scheduler

\mdhh{Table of Contents}
\textbullet\ \underline{Definitions and Theory}\quad
\textbullet\ \underline{References}\quad
\textbullet\ \underline{Objective}\quad
\textbullet\ \underline{Submission}

\mdhh{Definitions and Theory}
\textbullet\ Scheduling theory: \underline{slides} and \underline{textbook chapter}\\
\textbullet\ RM and EDF schedulers: \underline{slides} and \underline{textbook chapter}

A real-time task, $\tau_i$ is defined using the following parameters: $(\phi_i, p_i, c_i, d_i)$ where,

\begin{tabular}{@{}ll@{}}
\toprule
Symbol & Description \\
\midrule
$\phi_i$ & Phase (offset for the first job of a task) \\
$p_i$ & Period \\
$c_i$ & Worst-case execution time \\
$d_i$ & Deadline \\
\bottomrule
\end{tabular}

Hence, a real-time tast \emph{set} (of size `\emph{n}') is collection of such tasks, \emph{i.e.,} $\tau = {\tau_1, \tau_2, ... \tau_n}$.

\vadd{Every task satisfies $c_i \le d_i \le p_i$: a deadline may be shorter than the period (\emph{constrained} deadline) or equal to it (\emph{implicit} deadline), and phases may be non-zero.}

Given a real-time task set, the \emph{first} step is to check if the task set is \textbf{schedulable}, \emph{i.e.,} check whether all jobs of a task will meet their deadlines. For this purpose, multiple \textbf{schedulability tests} have been developed, each depending on the scheduling algorithm being used.

\hint{\textbullet\ remember that task is a set of parameters.\\
\textbullet\ We ``release'' multiple ``\emph{jobs}'' of each task, each with its own deadline\\
\textbullet\ if all jobs of all tasks meet their deadlines, then the system remains \emph{safe}.}

\mdhh{Schedulability Analyses}
As mentioned earlier, the exact schedulability test depends on the scheduling algorithm being used. In this MP you will develop two scheduling algorithms, RM and EDF, as mentioned earlier.
\vdelbegin{}
They have subtly different schedulability tests \textsuperscript{2}, based on system \textbf{utilization}.
\vdelend

Utilization is the fraction of the processor/CPU that is consumed by all the jobs of all the tasks in the system. For any given task, $tau_i$, the utilization of \emph{all} of its jobs is:
\[ U_i = \frac{C_i}{P_i} \]
Hence, the \emph{total} utilization for all the tasks in the system is,
\[ U = U_1 + U_2 ... U_n = \frac{C_1}{P_1} + \frac{C_2}{P_2} + ... \frac{C_n}{P_n} \]
\emph{i.e.,} utilization,
\[ U = \sum_{i=1}^{n}\frac{C_i}{P_i} \]

\mdhh{Utilization Tests}
\vnote{The heading reads ``Utilization bound,'' the item label ``a.'' is dropped, and the next sentence ends with the citation \textsuperscript{2}.}
a. The \textbf{utilization bound} for $n$ periodic tasks in \textbf{Rate Monotonic Scheduling} is defined as,
\[ UB_n = n.(2^{1/n} - 1) \]
\vdelbegin{; v1n replaces it with ``It is reported in the output file (see below).''}
Hence, a task set is \textbf{mostly} schedulable under the RM algorithm if,
\[ U < UB_n \]
\vadd{This bound is a \emph{sufficient} test, and only for implicit deadlines ($d_i = p_i$ for every task): a task set that does not pass it may still be schedulable, and when any $d_i < p_i$ the bound does not apply at all.}
\textbf{Always} check the response-time analysis bound for RM, \emph{i.e.,}
\[ R_i = c_i + \sum_{j\in hp(i)}\left\lceil \frac{R_i}{T_j} \right\rceil .\ c_j \]
For each task, we carry out the above analysis $\rightarrow$ stop when consecutive iterations provide the \textbf{same} values. At each stage, check if the response time for a task is less than or equal to its deadline
\[ \forall \tau_i: R_i < T_i \]
\vadd{The formula above reads $\forall \tau_i: R_i \le d_i$ instead, followed by: This analysis assumes all phases are 0 (every task released together at $t = 0$, the worst case). It is exact for fixed priorities when every $d_i \le p_i$ and all phases are 0; with non-zero phases it is only sufficient. Under RM, priority is by period (shorter period = higher priority) also when deadlines are shorter than periods.}
b. A task set is schedulable under the \textbf{Earliest Deadlines First Scheduling} if,
\[ U \le 1 \]
\vadd{This condition is exact only when every deadline equals its period ($d_i = p_i$). When any $d_i < p_i$, $U \le 1$ is necessary but \textbf{not} sufficient; use processor demand analysis instead: with all phases 0, the task set is schedulable if and only if $U \le 1$ and, at every absolute deadline $t$ up to the synchronous busy period,
\[ \sum_{i=1}^{n} \max\left(0, \left\lfloor \frac{t - d_i}{p_i} \right\rfloor + 1\right) c_i \le t \]
With non-zero phases this test is sufficient, not exact.}
\vdelend

\textbf{Note}: recall the policies for when,\\
\textbullet\ tasks have same periods (RM) or deadlines (EDF)

\mdhh{Objective}
The main objective of this MP is to write simulators that implement both, the RM and EDF algorithms. Given a task set, $\tau$ and parameters of its constituent tasks, you are expected to:

1. check the schedulability of the task set and\\
2. simulate, for \textbf{one hyperperiod}, the execution pattern of the task set

\hint{\textbullet\ remember that a hypeperiod is the LCM of the periods of all the tasks in the task set}

\vadd{A miss-free simulation of one hyperperiod from $t = 0$ proves schedulability only when all phases are 0. With non-zero phases the first deadline miss can occur as late as $\max_i \phi_i + 2H$, so decide the verdict by simulating at least that far (or by an analysis that is exact for the task set), even though the output shows only one hyperperiod.}

You can write your code in any programming language you prefer but it \textbf{must} compile down+ to an executable named, \texttt{sched}. The program will take the following \emph{command line} arguments:

{\setlength{\tabcolsep}{3pt}\begin{tabular}{@{}p{0.16\linewidth}p{0.4\linewidth}p{0.36\linewidth}@{}}
\toprule
command line flag & description & parameters \\
\midrule
\texttt{-i} & input file name with task list & a text file (see below for format) \\
\texttt{-e} & which scheduling algorithm to simulate & one of \texttt{rm} or \texttt{edf} \\
\texttt{-o} & output file name & a text file (see below for format) \\
\bottomrule
\end{tabular}}

For instance, if we want to simulate RM on an input file, \texttt{input.txt} and write the output to \texttt{output.txt},

\texttt{./sched -i input.txt -e rm -o output.txt}

\textbf{Note:}\\
\textbullet\ the order of flags is \textbf{not} guaranteed and\\
\textbullet\ +you must include a Makefile that generates an \textbf{executable} named \texttt{sched}

\mdhh{File Formats}
1. \textbf{Input file format} will follow the following template:
\begin{verbatim}
<task 1 name, phase, period, worst-case execution time,
 deadline> (comma separated on one line)
<task 2 name, phase, period, worst-case execution time,
 deadline>
...
\end{verbatim}
Here is an example (\underline{taskset.1.txt}):
\begin{verbatim}
T1, 0, 4, 1, 4
T2, 0, 6, 2, 6
T3, 0, 8, 2, 8
\end{verbatim}
2. \textbf{Output File Format}: you must follow this template \textbf{EXACTLY} otherwise the grading scripts will break and you will lose points.
\begin{verbatim}
<Scheduling algorithm Name -- one of RM or EDF>
One of <SCHEDULABLE/NOT SCHEDULABLE>
U = <utilization up to THREE decimal places>
UB = <computed utilization bound (up to THREE
 decimal places) for RM, "1.0" for EDF>
HYPERPERIOD = <hyperperiod/lcm of all task periods>
<EMPTY LINE>
<Time Unit> <Task Name or BLANK if empty>
 <DEADLINE_MISS(Taskname) if any>
\end{verbatim}
For the above example, and for \textbf{RM}, the \underline{output} will be:
\begin{verbatim}
RM
SCHEDULABLE
U = 0.833
UB = 0.780
HYPERPERIOD = 24

0 T1    6 T2    12 T1   18 T2
1 T2    7 T2    13 T2   19 T2
2 T2    8 T1    14 T2   20 T1
3 T3    9 T3    15      21 T3
4 T1    10 T3   16 T1   22
5 T3    11      17 T3   23
\end{verbatim}
The same example, under \textbf{EDF}, will print the following \underline{output},
\begin{verbatim}
EDF
SCHEDULABLE
U = 0.833
UB = 1.0
HYPERPERIOD = 24

0 T1    6 T2    12 T1   18 T3
1 T2    7 T2    13 T2   19 T2
2 T2    8 T1    14 T2   20 T2
3 T3    9 T3    15      21 T1
4 T3    10 T3   16 T1   22
5 T1    11      17 T3   23
\end{verbatim}
\textbf{Note:} the above output must be written to the output file name specified in the command line parameters.

\textbf{Deadline Misses:}

1. must be printed in the \textbf{same} cycle as they occur. For instance, in \underline{taskset.2.txt}, the first job of \texttt{T3} has the $D = 7$ and the job is only able to finish after \texttt{7} cycles (recall that the timeline starts at \texttt{0}). So, print the deadline miss in the $7^{th}$ cycle as shown below.
\begin{verbatim}
RM
NOT SCHEDULABLE
U = 0.936
UB = 0.780
HYPERPERIOD = 140

0 T1
1 T2
2 T2
3 T3
4 T1
5 T2
6 T2
7 T3  DEADLINE_MISS(T3)
\end{verbatim}
2. if \textbf{multiple jobs} miss their deadlines, then print them on the same line, with a space between the, \textbf{ordered by task name}, \emph{e.g.}, for some fictional task set,
\begin{verbatim}
21 T2 DEADLINE_MISS(T4) DEADLINE_MISS(T5)
\end{verbatim}

\mdhh{References}
\textsuperscript{1} ``\emph{Real time scheduling theory: A historical perspective}'' by Lui Sha, Tarek Abdelzaher, Karl-Erik \AA rz\'en, Anton Cervin, Theodore Baker, Alan Burns, Giorgio Buttazzo, Marco Caccamo, John Lehoczky, and Aloysius K. Mok. Real-time systems 28 (2004): 101-155.

\textsuperscript{2} ``\emph{Scheduling Algorithms for Multiprogramming in a Hard-Real-Time Environment}'' by C. L. Liu and James W. Layland. J. ACM 20, 1 (Jan. 1973), 46--61. https://doi.org/10.1145/321738.321743

\medskip
taskset.1.txt:
\begin{verbatim}
T1, 0, 4, 1, 4
T2, 0, 6, 2, 6
T3, 0, 8, 2, 8
\end{verbatim}
taskset.2.txt:
\begin{verbatim}
T1, 0, 4, 1, 4
T2, 0, 5, 2, 5
T3, 0, 7, 2, 7
\end{verbatim}
\end{specbox}

\newpage
\section{False-Unschedulable Decisions}
\label{app:errors}

\begin{figure}[ht]
\centering
\includegraphics[width=\columnwidth]{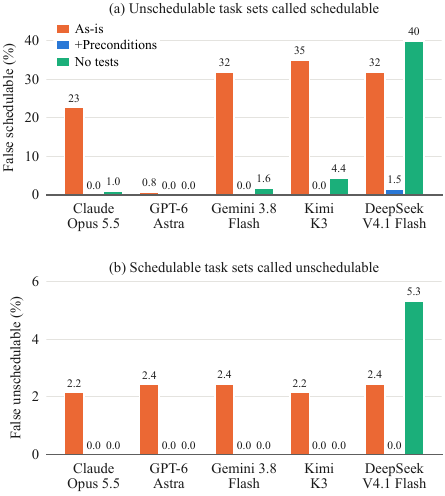}
\caption{Wrong schedulability decisions by direction, model, and specification version (RM and EDF runs combined). 
(a) False-schedulable decisions, as in Figure~\ref{fig:falsesched}. 
(b) False-unschedulable decisions; note the different $y$-axis scale.}
\label{fig:errors}
\end{figure}

Figure~\ref{fig:errors} separates the two kinds of wrong decision.
False-unschedulable decisions are rare.
With the as-is specification (v1), every program that builds makes this mistake, 
and each model's programs call 2.2--2.4\% of the schedulable task sets unschedulable.
All of these runs are under RM on task sets with release offsets:
the programs apply RTA as the specification states, 
and with offsets RTA is only sufficient (\S\ref{sec:background}).
With the preconditions stated (v1p), no program makes this mistake.
Without stated tests (v1n), only DeepSeek V4.1 Flash does:
one of its programs decides RM schedulability with the Liu--Layland bound alone,
and another applies RTA to task sets with offsets.

\end{document}